\documentclass{aa}
\makeatletter
\newcommand{\cormark}{\unskip\hbox{\@textsuperscript{\normalfont$\star$}}}
\makeatother

\usepackage{orcidlink}
\usepackage{CJKutf8}
\usepackage{graphicx}
\usepackage{txfonts}
\usepackage{subcaption}
\usepackage{lscape}
\usepackage{placeins}
\usepackage{makecell}
\usepackage{tabularx}
\usepackage{array}
\usepackage{hyperref}
\usepackage{multirow}
\usepackage{booktabs}
\usepackage{enumitem}

\begin{document}

\title{Near-infrared activity evolution and dust coma properties of interstellar comet 3I/ATLAS from the SYSU 80 cm Infrared Telescope}

\subtitle{}

\author{
   Yun Shi~\texorpdfstring{\begin{CJK*}{UTF8}{gbsn}史韵\end{CJK*}}{}\orcidlink{0009-0003-0141-5793}\inst{1}
   \and
   Qing Zhang~\texorpdfstring{\begin{CJK*}{UTF8}{gbsn}张庆\end{CJK*}}{}\orcidlink{0000-0003-2263-5165}\inst{2}
   \and
   Bin Ma~\texorpdfstring{\begin{CJK*}{UTF8}{gbsn}马斌\end{CJK*}}{}\orcidlink{0000-0002-6077-6287}\inst{1,3}\thanks{Corresponding authors: B. Ma (mabin3@mail.sysu.edu.cn), J.-Y. Li (lijianyang@mail.sysu.edu.cn)}
   \and
   Jinji Li~\texorpdfstring{\begin{CJK*}{UTF8}{gbsn}李晋基\end{CJK*}}{}\orcidlink{0009-0000-6955-0594}\inst{1}
   \and
   Pu Lin~\texorpdfstring{\begin{CJK*}{UTF8}{gbsn}林浦\end{CJK*}}{}\orcidlink{0009-0007-2850-9908}\inst{1}
   \and
   Haonan Yang~\texorpdfstring{\begin{CJK*}{UTF8}{gbsn}杨浩楠\end{CJK*}}{}\orcidlink{0009-0007-2408-9221}\inst{1}
   \and
   Zhongnan Dong~\texorpdfstring{\begin{CJK*}{UTF8}{gbsn}董仲南\end{CJK*}}{}\orcidlink{0009-0003-5592-3734}\inst{1,4}
   \and
   Jiaqi Lin~\texorpdfstring{\begin{CJK*}{UTF8}{gbsn}林家琪\end{CJK*}}{}\orcidlink{0000-0002-3134-9526}\inst{1,5}
   \and
   Ruichen Gao~\texorpdfstring{\begin{CJK*}{UTF8}{gbsn}高睿辰\end{CJK*}}{}\orcidlink{0009-0008-9564-0276}\inst{1}
   \and
   Fangyu Xu~\texorpdfstring{\begin{CJK*}{UTF8}{gbsn}许方宇\end{CJK*}}{}\inst{6}
   \and
   Bin Li~\texorpdfstring{\begin{CJK*}{UTF8}{gbsn}李彬\end{CJK*}}{}\inst{7}
   \and
   Yanjie Liu~\texorpdfstring{\begin{CJK*}{UTF8}{gbsn}刘燕杰\end{CJK*}}{}\inst{7}
   \and
   Zhijian Xu~\texorpdfstring{\begin{CJK*}{UTF8}{gbsn}徐智坚\end{CJK*}}{}\inst{7}
   \and
   Jun Tian~\texorpdfstring{\begin{CJK*}{UTF8}{gbsn}田君\end{CJK*}}{}\inst{7}\orcidlink{0000-0001-9341-4007}
   \and
   Haibin Zhao~\texorpdfstring{\begin{CJK*}{UTF8}{gbsn}赵海斌\end{CJK*}}{}\inst{7}\orcidlink{0000-0001-9059-5623}
   \and
   Ramotholo Sefako\inst{8}
   \and
   Zhiwei Chen~\texorpdfstring{\begin{CJK*}{UTF8}{gbsn}陈志维\end{CJK*}}{}\inst{9}
   \and
   Hanjie Tan~\texorpdfstring{\begin{CJK*}{UTF8}{gbsn}谭瀚杰\end{CJK*}}{}\orcidlink{0000-0002-6144-3062}\inst{2}
   \and
   Tairan Deng~\texorpdfstring{\begin{CJK*}{UTF8}{gbsn}邓泰然\end{CJK*}}{}\inst{2}
   \and
   Lingrui Zhai~\texorpdfstring{\begin{CJK*}{UTF8}{gbsn}翟灵睿\end{CJK*}}{}\inst{2}
   \and
   Jian-Yang Li~\texorpdfstring{\begin{CJK*}{UTF8}{gbsn}李荐扬\end{CJK*}}{}\orcidlink{0000-0003-3841-9977}\inst{2,10}\cormark
}

\institute{
   School of Physics and Astronomy, Sun Yat-sen University, Zhuhai, China
   \and
   Planetary Environmental and Astrobiological Research Laboratory (PEARL), School of Atmospheric Sciences, Sun Yat-sen University, Zhuhai, China
   \and
   CSST Science Center for the Guangdong-Hong Kong-Macau Greater Bay Area, Zhuhai, China
   \and
   National Astronomical Observatories, Chinese Academy of Sciences, Beijing, China
   \and
   Shanghai Astronomical Observatory, Chinese Academy of Sciences, Shanghai, China
   \and
   Yunnan Observatories, Chinese Academy of Sciences, Kunming, China
   \and
   Purple Mountain Observatory, Chinese Academy of Sciences, Nanjing, China
   \and
   South African Astronomical Observatory, Cape Town, South Africa
   \and
   China Three Gorges University, Yichang, China
   \and
   Xinjiang Astronomical Observatory, Chinese Academy of Sciences, Urumqi, China
}


  \abstract
   {}
   {We aim to characterize the near-infrared brightness and the coma structure of interstellar comet 3I/ATLAS across perihelion, and constrain the heliocentric dependence of its dust.}
   {We monitored 3I/ATLAS in the $J$ band from 2025 July to 2026 March with the Sun Yat-sen University 80\,cm infrared telescope, supplemented by $JHK_s$ photometry from the Infrared Survey Facility. Aperture photometry was performed on comet-aligned stacks with a fixed projected radius of 5000\,km. We constructed the light curve, fitted it with a phase-corrected power law, and derived the $Af\rho$ proxy and the multi-aperture coma profile.}
   {The comet brightened from $J=16.69\pm0.09$\,mag at $r_H=4.43$\,au to $14.52\pm0.02$\,mag at 2.32\,au before perihelion, and faded from $14.07\pm0.09$\,mag at 2.97\,au to $18.03\pm0.19$\,mag at 4.87\,au after perihelion. The brightness index is consistent across perihelion, $n_{\rm pre}=3.35\pm0.25$ and $n_{\rm post}=3.46\pm0.20$, and so is the $Af\rho$ proxy, which follows $Af\rho\propto r_H^{-k}$ with $k_{\rm pre}=1.40\pm0.27$ and $k_{\rm post}=1.46\pm0.19$. The multi-aperture profile index is $\gamma=1.17\pm0.13$ over 2.97--4.87\,au after perihelion, indicating a nearly steady coma. Both indices are shallower than the insolation-driven values $n=4$ and $k=2$; a heliocentric ejection velocity $v\propto r_H^{-1/2}$ can account for much of the difference, giving $k_{\rm eff}\approx1.90$--$1.96$.}
   {The $J$-band brightness of 3I/ATLAS shows no significant pre- to post-perihelion asymmetry, and the scattering cross-section within the aperture does not track the instantaneous gas production.}


   \titlerunning{$J$-band photometry of 3I/ATLAS}
   \authorrunning{Y. Shi et al.}
   \maketitle
\nolinenumbers

\section{Introduction}

Six years after the discoveries of 1I/'Oumuamua and 2I/Borisov \citep{Williams2017, Borisov2019}, the third interstellar object, 3I/ATLAS (C/2025 N1, hereafter “3I”), was discovered on 2025 July 1 by the ATLAS survey telescopes \citep{Denneau2025}. Its highly hyperbolic orbit (eccentricity $e \sim 6.1$), high velocity ($v_{\infty} \sim 58~\mathrm{km~s^{-1}}$), and almost completely retrograde orbit (inclination $\sim175^\circ$) confirm its interstellar origin. The comet reached perihelion at $q \sim 1.37$ au on October 29 2025, offering a limited but valuable observing window. These interstellar objects provide rare opportunities to directly probe the building blocks of planetary systems beyond the Solar System \citep{2025SSRv..221..122I}.

Observations obtained shortly after discovery quickly established 3I as a highly active comet. Early imaging revealed a prominent dust coma even at heliocentric distances beyond 4 au \citep{Seligman2025, Jewitt2025_HST}. Pre-discovery observations from the Zwicky Transient Facility and TESS show that 3I was active at heliocentric distances further than $\sim6$ au, with a gradual brightening consistent with sustained dust production \citep{Ye2025, Feinstein2025, Martinez2025}. As the comet approached perihelion, space-based observations revealed an even more rapid increase in brightness \citep{Zhang2026}, indicative of intensified activity likely driven by highly volatile species or distributed dust sources.

Spectroscopic observations provide key insights into both the dust properties and volatile composition of 3I. Optical reflectance spectra consistently exhibit a red continuum slope similar to D-type asteroids, trans-Neptunian objects, and other primitive bodies \citep{Opitom2025, Yang2025_ice, deLaFuente2025}. At large heliocentric distances, the coma appears strongly dust-dominated, with little or no detectable gas emission from typical cometary species such as CN, C$_2$, or C$_3$ \citep{Opitom2025, Puzia2025}. Nevertheless, infrared and ultraviolet observations reveal significant volatile activity, including H$_2$O, CO$_2$, and CO, as well as icy grains in the coma \citep{Xing2025, Yang2025_ice, Cordiner2025}. Notably, 3I exhibits an unusually high CO$_2$/H$_2$O ratio compared to typical Solar System comets, suggesting either intrinsic compositional differences or evolutionary processing \citep{Maggiolo2026}.

Beyond volatile abundances, recent measurements of isotopic ratios provide further constraints on the formation environment of 3I. The unusually high D/H ratio in water, nitrogen isotopic composition close to the interstellar medium value, and anomalous carbon isotopic ratios suggest that its volatile materials experienced limited thermal processing and may have originated from a cold molecular cloud environment \citep{opitom2026, Cordiner2026, SalazarManzano2026}. These isotopic signatures point to a formation pathway distinct from that of Solar System comets and provide independent evidence that 3I preserves primitive material from another planetary system. Together, these spectroscopic and isotopic constraints indicate that 3I preserves chemical signatures from an environment substantially different from that of Solar System comets, motivating comprehensive characterization of its dust and activity evolution.

As the comet evolved during its perihelion passage, its composition showed significant changes. Pre-perihelion observations indicate a carbon-chain-depleted composition, while post-perihelion spectra reveal more typical abundances of CN, C$_2$, and C$_3$ relative to H$_2$O \citep{SalazarManzano2025, Lazzarin2026, Kawakita2026, SantanaRos2026}. At the same time, the CO$_2$/H$_2$O ratio appears to decrease after perihelion \citep{Shinnaka2026}, and continued activity is likely sustained by icy grains and extended sources in the coma \citep{Belyakov2026}. These trends suggest that different layers of the nucleus, possibly processed to varying degrees during its long interstellar journey, are exposed during the comet's evolution.

Ground-based photometric observations of 3I before perihelion have been carried out by a variety of facilities, providing multi-band constraints on its brightness evolution. Surveys and follow-up observations from facilities such as ATLAS \citep{Tonry2025}, the Vera C. Rubin Observatory \citep{Chandler2026}, and other ground-based facilities \citep{Kareta2025, JewittLuu2025, Frincke2026, FraserGillan2026, Hartman2026, SantanaRos2025, SantanaRos2026, Wesolowski2026} have provided broadband photometry, high-cadence time-series measurements, and multi-filter coverage. Despite the diversity of instruments and bandpasses, the pre-perihelion light curves reported by these facilities exhibit broadly consistent behavior. The brightness evolution is generally characterized by a smooth and continuous increase as the comet approaches the Sun, with no evidence of short-term periodic modulation in most datasets.

Post-perihelion ground-based light curves with comparable temporal coverage remain scarce. To date, the overall brightness evolution has mainly been discussed in the context of a global secular light curve and its placement within cometary evolutionary diagrams \citep{Ferrin2026}.

Some of the bandpasses used by these facilities extend into the near-infrared regime, including the $z$ and $y$ bands of the Vera C. Rubin Observatory \citep{Chandler2026}, as well as the Sloan $i'$ and $z'$ bands and the Johnson--Cousins $I$ band employed by the BHTOM telescope network \citep{FraserGillan2026}. However, time-domain photometric observations in the near-infrared remain limited, particularly in terms of continuous monitoring. This limitation is significant given that large dust grains are likely to dominate the coma of 3I \citep{Ren2026}, for which near-infrared observations are expected to provide good constraints on dust properties and activity.

In this work, we present a long-term photometric campaign of 3I in the $J$ band, covering both pre- and post-perihelion phases. Section~2 introduces the facilities we used, the Sun Yat-sen University (SYSU) 80\,cm Infrared Telescope and the Infrared Survey Facility (IRSF), the observations, and the data reduction and photometric procedures. Section~3 presents the resulting light curve and its heliocentric characteristics. Section~4 discusses the implications of the observations on the dust properties and activity evolution. Section~5 summarizes our conclusions.

\section{Observations and data reduction}

\subsection{Facilities and observations}

3I approached the Sun from the Sagittarius region near the galactic center. It became increasingly difficult to observe from Earth in late September as it approached solar conjunction, reached perihelion on October 29 during conjunction, and became observable again in early November as it began to travel away from the inner solar system.

Our observations began on 2025 July 3, shortly after its discovery. During the pre-perihelion phase, observations were attempted on 18 nights in July, 4 nights in August, and 2 nights in September. However, early photometry was severely contaminated by the dense star field near the galactic plane, limiting the usable pre-perihelion dataset to 13 nights. The comet became unobservable during solar conjunction, ending our pre-perihelion campaign. Post-perihelion monitoring started with a single $K$-band observation on 2025 November 7. Regular $J$-band monitoring restarted from 2026 January 10, delayed by an instrument upgrade, and continued until March 9. Over this period, $J$-band observations yielded 26 usable nights. The post-perihelion campaign ended in early March when the comet became too faint for $J$-band detection. Gaps in the monitoring were caused by bad weather, bright Moon, and the aforementioned instrument upgrade.

Observations were primarily carried out with SYSU 80\,cm Infrared Telescope in the $J$-band, supplemented by the IRSF in $J$/$H$/$K_s$-band in July.

The Sun Yat‑sen University (SYSU) 80\,cm Infrared Telescope is located at the Lenghu site (N 38°35\arcmin54\arcsec, E 93°54\arcmin14\arcsec) on the Tibetan Plateau, China. The telescope features a reflective Cassegrain optical design with two Nasmyth foci for the Mauna Kea Observatories (MKO)  $J$ and $K$ band observations and a focal ratio of $f/8$. The pixel scale is $0.485''$\,pixel$^{-1}$, corresponding to a $15\,\mu$m pixel, with a blind‑pointing accuracy better than $10''$ and an open‑loop tracking error of $\sim0.3''$ over a typical 20s exposure. More technical details of the telescope can be found in \citet{Dong2026}.

Three detector configurations were used during the SYSU 80\,cm observing campaign due to instrument upgrades.
The primary time-series photometric monitoring of 3I was conducted using this facility in the MKO $J$ band.
During pre-perihelion (July 3 to September 7 2025), we used a science‑grade deep-cooled InGaAs camera YNAOIR with a 20\,s exposure time.
Following perihelion, the observations were temporarily conducted with the commercial InGaAs camera sNIRII 640 \footnote{\url{https://www.touptekphotonics.com}} from 2026 January 10 to January 27, using a 5\,s exposure time. The upgraded YNAOIR system was subsequently restored and used for observations from 2026 January 29 to March 9.
A single $K$-band observation was obtained on 2025 November 7 using the HgCdTe (MCT) Mosaic detector \citep{Qu2025}. The MCT observation is included in the observing log but is not used in the $J$-band light curve analysis.

We performed comet observations using the ephemerides from the JPL HORIZONS service \citep{Giorgini1996} for the telescope pointing with sidereal tracking. The telescope pointing was updated every 10–20 minutes to ensure that the comet remained within the field of view. Within each pointing interval, the effective on-source integration is shorter than the nominal interval owing to readout overhead and the removal of frames taken while the telescope was still settling or affected by tracking jitter. The resulting mean usable integration per pointing is $\sim$570~s ($114\times5$~s) for the sNIRII 640 camera and $\sim$540~s ($27\times20$~s) for YNAOIR.
The maximum non-sidereal movement of the comet during each exposure was less than 0.56$''$ (1.15 pixels), smaller than the typical seeing-limited PSF size and therefore has a negligible impact on the aperture photometry. Residual non-sidereal motion of the target was later accounted for in image stacking.

In addition to the SYSU 80\,cm monitoring campaign, complementary near-infrared observations were obtained with the 1.4\,m Infrared Survey Facility (IRSF) at the South African Astronomical Observatory. The observations were acquired using the Simultaneous-3color Infrared Camera for Unbiased Surveys (SIRIUS), which is equipped with three 1024 $\times$ 1024 HgCdTe arrays to obtain simultaneous imaging in the MKO $J$, $H$, and $K_s$ bands over a field of view of approximately $7.8^\prime \times 7.8^\prime$ with a pixel scale of $0.45''$\,pixel$^{-1}$ \citep{2003SPIE.4841..459N}. The IRSF observations were carried out from 2025 July 25 to July 28 in the $J$, $H$, and $K_s$ bands (Table \ref{tab:obslog}).
These multi-band observations provide additional constraints on the near-infrared color of 3I, and the derived $J-K_s$ color is used in Section 4.1.

A summary of the observations used in this work after quality selection is compiled in Table~\ref{tab:obslog}, and the detailed information of instruments can be found in Table~\ref{tab:instrument}.

\subsection{Data reduction and photometry}
\label{subsec:reduction}

Data reduction was performed using a dedicated pipeline designed to extract reliable cometary fluxes within crowded stellar fields. The raw frames from both the SYSU 80\,cm and IRSF observations were preprocessed via standard reduction, including bias subtraction, dark-current correction, and flat-field division. Bad-quality frames were discarded based on several quality control criteria, such as elongated stellar profiles, exceptionally large full-width at half maximum (FWHM) values, or an insufficient number of reference stars.

Because the comet was faint and remained below the single-frame detection limit throughout most of the tracking period, image co-addition was needed to achieve a sufficient signal-to-noise ratio ($S/N$). To optimize both instrumental calibration and cometary flux extraction, we produced two different types of stacking from the same set of qualified frames for each night:
\begin{itemize}
    \item Sidereal-aligned median stacking: Frames were aligned on background stars to preserve the stellar point-spread function (PSF). Stellar catalogs extracted from these stacks via SExtractor \citep{Bertin1996} were processed through SCAMP \citep{Bertin2006} to extract the astrometry of stars and then cross-matched with the 2MASS $J$/$K_s$-band catalog to derive photometric zero points. We neglected the minor color-term correction between the $K$ filter and the 2MASS $K_{\text{s}}$ band, as the current data volume is insufficient for a robust empirical measurement, and the resulting offset is expected to be well within our baseline photometric uncertainties.
    \item Comet-aligned median stacking: Images were shifted and aligned based on the predicted cometary positions calculated from the JPL HORIZONS ephemerides. A median stacking algorithm was applied to enhance the cometary signal, effectively removing cosmic rays and averaging out background stars as trailed sources.
\end{itemize}

Utilizing the zero points derived from the sidereal stacks, cometary fluxes were extracted from the comet-aligned images at the ephemeris-predicted positions to compute the final magnitudes. For each pointing, we added the zero-point uncertainty in quadrature to the flux uncertainty expressed in magnitudes to obtain the quoted uncertainty in the comet magnitude. The zero point
was determined separately for each pointing and instrument. We applied no additional zero-point uncertainty common to all instruments. The aperture photometry was performed using a series of circular apertures with fixed projected physical radii ranging from $5000$ to $10000~\mathrm{km}$ at the comet to examine the aperture dependence of the measured brightness. While smaller apertures yielded tighter photometric uncertainties, larger apertures were increasingly susceptible to background contamination and field stars—particularly for the pre-perihelion observations obtained at low Galactic latitudes ($|b| \lesssim 20^\circ$).

Therefore, for the SYSU 80\,cm observations, the $5000~\mathrm{km}$ radius aperture was adopted for the primary light curve analysis as the optimal compromise between photometric precision, contamination control, and temporal completeness. This physical radius corresponds to an angular diameter of $8''\text{--}13''$ during the pre-perihelion phase and $6''\text{--}14''$ post-perihelion. Measurements within larger apertures ($5500\text{--}10000~\mathrm{km}$) were used for aperture-dependency analysis, although these measurements are not available for all epochs due to contamination rejection. For consistency, the same $5000~\mathrm{km}$ aperture radius was adopted for the IRSF observations. Since SIRIUS simultaneously acquires images in the $J$, $H$, and $K_s$ bands, photometry was performed using the same physical aperture in each band. The $J-K_s$ color was then derived from the calibrated magnitudes as $m_J-m_{K_s}$.

The temporal sampling of the resulting light curve is not uniform because the telescope pointing defines the natural unit of stacking and calibration. Pre-perihelion, the number of usable frames per night was limited by the crowded field, and all usable frames of each night were combined into a single photometric point, with total integrations of $\approx$15--55~min for the SYSU data and $\approx$1.3--3.4~hr for the IRSF/SIRIUS nights. Post-perihelion, one photometric point was derived per telescope pointing, with a mean usable integration of $\approx$570~s (sNIRII 640) or $\approx$540~s (YNAOIR); a few low-$S/N$ nights consist of a single, longer integration of $\approx$25--55~min. The number of photometric points and the mean usable integration per point for each night are listed in the last two columns of Table~\ref{tab:obslog}, and the individual points are shown in Fig.~\ref{fig:lc}. The individual pointings obtained on the same night are not independent: their residuals share a night-to-night component of about 0.13 mag, whereas the quoted point-to-point errors would imply 0.03 mag. The covariance of the fit is therefore estimated with one cluster per observing night.

\section{Results}
\subsection{Secular light curve and joint heliocentric-phase modeling}
\label{lightcurve}

\begin{figure}
\centering
\includegraphics[width=\columnwidth]{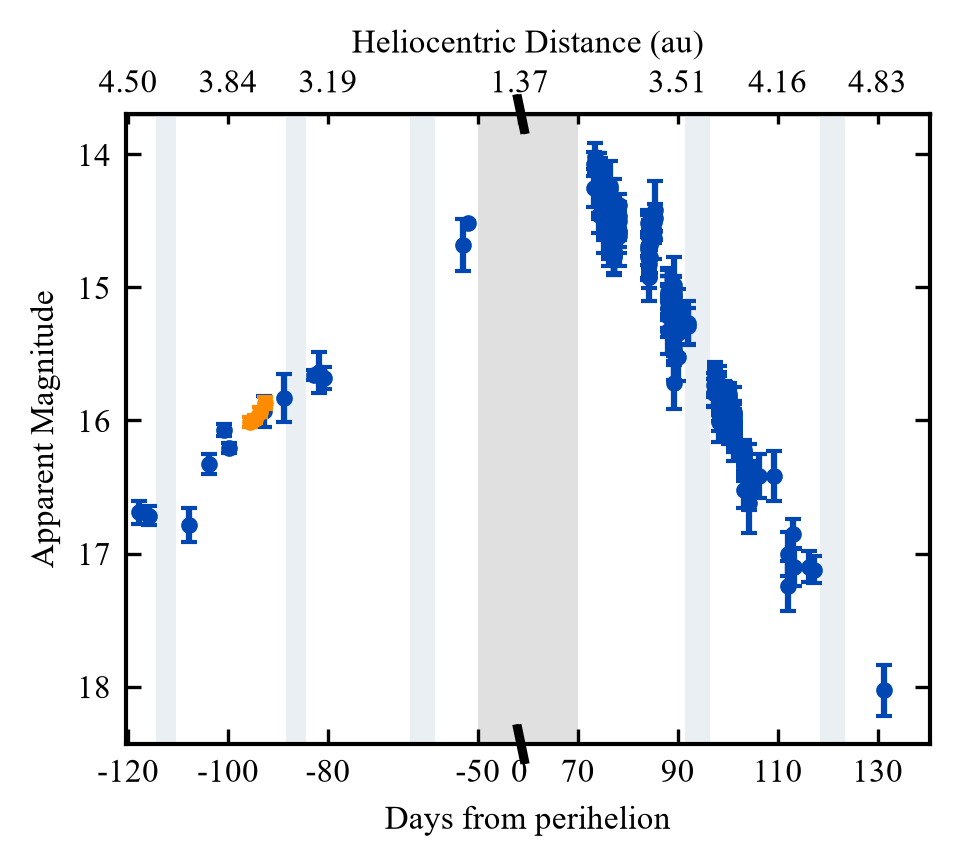}
\caption{Light curve of the interstellar comet 3I as a function of time relative to perihelion ($t - t_{\mathrm{p}}$, in days), where $t_{\mathrm{p}}$ corresponds to the perihelion epoch (UTC 2025-10-29.48260). The lower x-axis represents time relative to perihelion, while the upper x-axis shows the corresponding heliocentric distance ($r_{\mathrm{H}}$). The blue symbols represent the $J$-band photometry obtained with the SYSU 80\,cm Infrared Telescope, while the orange symbols show the $J$-band measurements from IRSF/SIRIUS. These two datasets are combined to construct the $J$-band light curve. The gray shaded region indicates the interval during which the comet was unobservable from Earth or not monitored due to instrumental upgrades; the time and heliocentric distance axes are discontinuous across this interval. The pale blue regions mark periods when the Moon–comet angular separation was smaller than 30°. Post-perihelion, each symbol corresponds to one telescope-pointing stack with a mean usable integration of $\approx$9.5 min (Table~\ref{tab:obslog}); nights with multiple pointings therefore appear as vertical clusters. Pre-perihelion, each night was combined into a single point.}
\label{fig:lc}
\end{figure}

The observed $J$-band light curve is shown in Fig.~\ref{fig:lc}. Before perihelion, the comet exhibits a brightening trend. Its apparent magnitude in the $J$ band brightened from $16.69 \pm 0.09$ mag ($t = -118$ days, $r_H$ = 4.43 au) to $14.52 \pm 0.02$ mag ($t = -52$ days, $r_H$ = 2.32 au). After perihelion, the comet was first detected again at $t = +73$ days with a magnitude of $14.07 \pm 0.09$ mag ($r_H$ = 2.97 au). It subsequently faded to $18.03 \pm 0.19$ mag ($t = +131$ days, $r_H$ = 4.87 au) and eventually fell below the detection limit of our instrument.

The IRSF J-band magnitude measured on July 28 ($t = -93$ days) is $15.87 \pm 0.05$ mag, which is consistent within 1$\sigma$ with the measurement from the SYSU 80 cm Infrared Telescope on the same night. This agreement supports the internal consistency of the photometric calibration between the two datasets.

To interpret the light curve (Fig.~\ref{fig:lc}) in terms of the activity evolution of 3I, the effects of distance and phase angle must be corrected. To this end, we determine the heliocentric index $n$ of the pre- and post-perihelion light curve data separately.

Following \citet{JewittLuu2025}, the apparent magnitude in the $J$ band can be written as
\begin{equation}
m_J = M_J + 2.5 \log_{10} \left( r_H^n \Delta^m \right) - 2.5 \log_{10} \Phi(\alpha),
\label{eq:magnitude}
\end{equation}
where $m_J$ is the observed magnitude, $r_H$ is the heliocentric distance, $\Delta$ is the geocentric distance, $\alpha$ is the phase angle, and $\Phi(\alpha)$ is the phase function, which is usually normalized to 1 at $\alpha=0^\circ$. The parameter $M_J$ represents the magnitude normalized to $r_H = 1$ au, $\Delta = 1$ au, and $\Phi(\alpha)=1$. The index $n$ is the heliocentric index characterizing the observed coma brightness and $m$ the geocentric one. By construction, $n=2$ corresponds to a body of constant scattering cross-section, and $n=4$ to a dust production rate varying as $r_{\rm H}^{-2}$ at constant ejection velocity \citep{JewittLuu2025}.

In this work, the photometry is performed using a fixed projected physical aperture of 5000\,km radius at the comet, ensuring a consistent sampling of the inner coma across all epochs. For such a fixed linear aperture, the observed flux follows the standard inverse-square geometric dilution with geocentric distance, and we therefore adopt $m = 2$.

Following \citet{JewittLuu2025}, the phase function is approximated as
\begin{equation}
-2.5 \log_{10} \Phi(\alpha) = \beta \alpha,
\end{equation}
where $\beta$ is treated as a free parameter and is constrained jointly with the heliocentric index in the Bayesian analysis.

\begin{figure}
\centering
\includegraphics[width=\columnwidth]{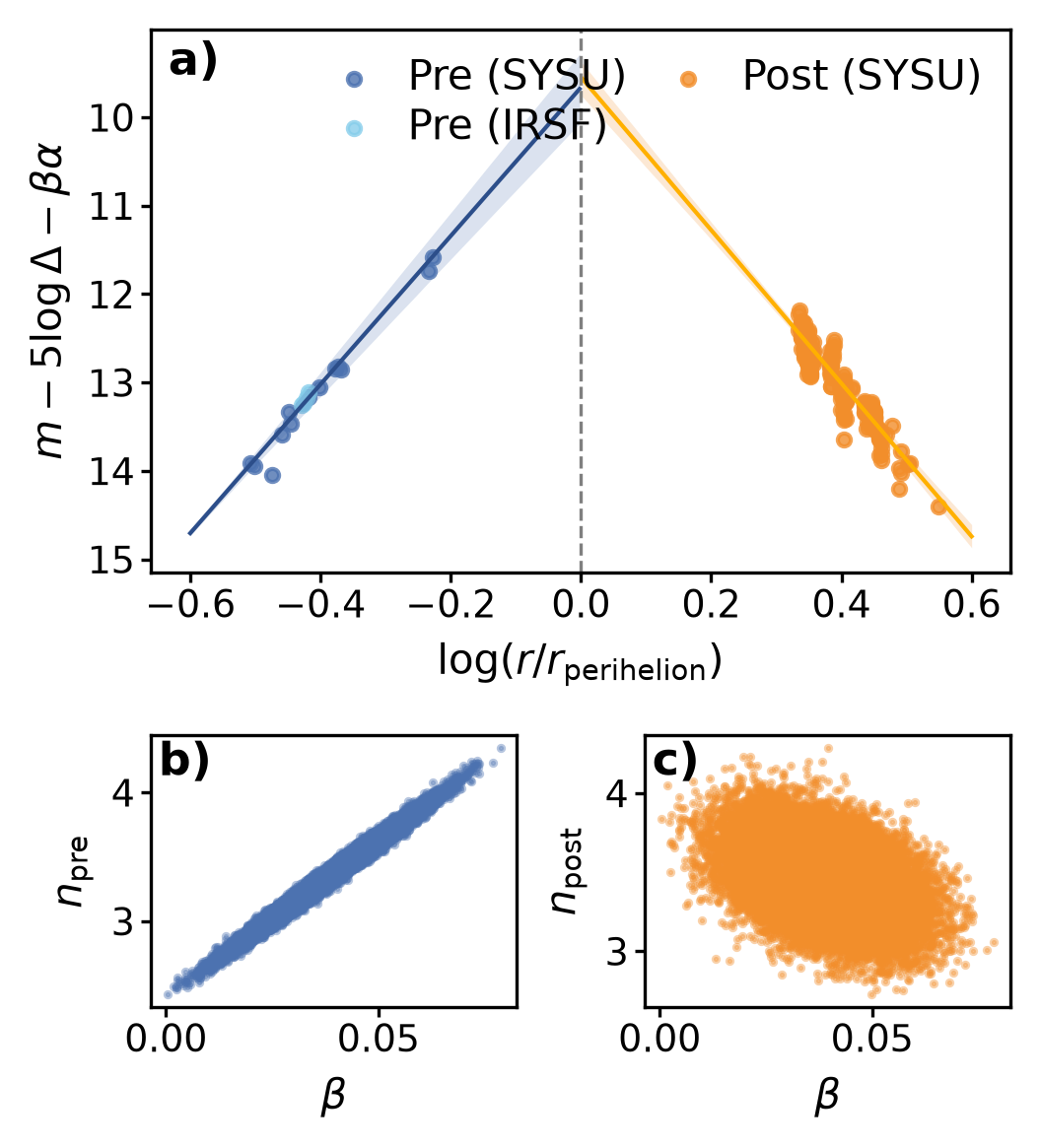}
\caption{Joint Bayesian MCMC constraints on the heliocentric index $n$ and phase coefficient $\beta$ for comet 3I.
Panel a: Phase- and distance-corrected $J$-band magnitude $y$ as a function of the heliocentric distance $r_H$ for the pre-perihelion (dark blue: SYSU; light blue: IRSF) and post-perihelion (orange) subsets. Solid curves are the best-fit posterior medians and shaded regions the 68\% credible intervals.
Panels b and c: joint posterior distributions of $\beta$ with the pre-perihelion index $n_{\rm pre}$ (b, blue) and the post-perihelion index $n_{\rm post}$ (c, orange). The MCMC posterior samples are shown as light points. A strong degeneracy between $\beta$ and $n_{\rm pre}$ is evident before perihelion (Pearson correlation coefficient of 0.99), arising from the monotonic anti-correlation of $r_H$ and $\alpha$; the correlation is much weaker after perihelion ($\sim$-$0.42$).}
\label{fig:MCMC}
\end{figure}

With these assumptions, we define a phase- and distance-corrected magnitude
\begin{equation}
y = m_J - 5 \log_{10} \Delta - \beta \alpha
= 2.5n \log_{10} r_H + M_J.
\end{equation}
We fit $n$ and $\beta$ simultaneously using a Bayesian Markov Chain Monte Carlo (MCMC) framework \citep{hogg2010fitting}. Flat priors were adopted for all five parameters. Three independent chains of 6000 steps were run and the first half of each was discarded; the Gelman--Rubin statistic is $\hat{R}<1.01$ for all parameters. The results are shown in Fig.~\ref{fig:MCMC} with separate \(n\) and \(M_J\) for the two branches and a single phase coefficient shared between them.

We obtain a pre-perihelion index of $n = 3.35\pm 0.25$ ($M_J = 8.51 \pm 0.47$) and a post-perihelion value of $n = 3.46 \pm 0.20$ ($M_J = 8.35 \pm 0.26$). No significant asymmetry in the heliocentric brightness dependence is detected across perihelion.

The joint fit yields $\beta = 0.039 \pm 0.010\ \mathrm{mag\,deg}^{-1}$. Because $\log_{10} r_{\mathrm{H}}$ and $\alpha$ are anti-correlated and change monotonically over the pre-perihelion phase (Pearson $-0.97$), the pre-perihelion data cannot separate heliocentric brightening from the phase-angle correction. The correlation between $\beta$ and $n_{\mathrm{pre}}$ is $0.99$, so $98\%$ of the variance of $n_{\mathrm{pre}}$ originates in $\beta$; in the post-perihelion data, where the sampling in $r_{\mathrm{H}}$ and $\alpha$ is less monotonic, the correlation with $n_{\mathrm{post}}$ is $-0.42$ (panels b and c of Fig.~\ref{fig:MCMC}). $\beta$ is therefore effectively determined by the post-perihelion branch and transferred to the pre-perihelion branch through the shared coefficient. This assumes that the phase function is the same on both sides of perihelion. Varying $\beta$ by one standard deviation moves $n_{\mathrm{pre}}$ by $\pm 0.25$ and $n_{\mathrm{post}}$ by $\pm 0.05$.

Overall, $\beta$ is consistent with both the joint-fit result and previous empirical phase functions, including measurements from other comets at small phase angles (e.g.,  Marcus-type phase behavior $\beta = 0.02 - 0.04 ~\mathrm{mag\cdot deg^{-1}}$), as found by \citet{Schleicher1998, Marcus2007, SchleicherMarcus2010, Schleicher2011}. It is also broadly consistent with the HST measurement of $\beta = 0.035 \pm 0.003~\mathrm{mag\cdot deg^{-1}}$ with the wideband filter F350LP \citep{Hui2026}, noting that differences due to different aperture sizes are expected.

Finally, we note that the photometric scatter in our dataset is comparable to the expected amplitude of the opposition surge (typically $\lesssim 0.2$ mag; \citealp{Hui2026, Moreno2026}). As a result, introducing additional parameters to describe an opposition-surge component does not lead to a significant improvement in the fit. We thus adopt the linear phase function, and the derived $\beta$ should be regarded as a constrained parameter for $J$-band rather than a precise physical measurement.

We additionally searched for short-period variability in the post-perihelion data, motivated by the intra-night sampling of the per-pointing photometry (Table~\ref{tab:obslog}). After removing the secular trend, we applied a Lomb--Scargle periodogram to both the individual points and the nightly binned points, and tested the candidate peaks by phase folding and phase dispersion minimization (PDM) \citep{Stellingwerf1978}. No significant modulation is found: the strongest peak ($\approx12.5$ h) leaves the phase-folded dispersion essentially unchanged (PDM $\approx1$). Given the typical precision of the individual post-perihelion measurements ($\sim0.05$ mag; Table~\ref{tab:obslog}), a modulation at the $\sim0.5$ mag level reported for 3I \citep{FraserGillan2026} would have been detectable within our phase coverage. The absence of such modulation therefore indicates that the scattering cross-section within the aperture responds only weakly to short-term changes in the production rate. We return to the possible origin of this slow response in Section~\ref{subsec:symmetry}.

\subsection{The $Af\rho$ proxy and temporal evolution}
\label{subsec:k}

To quantitatively evaluate the dust production level and the physical properties of the coma of 3I, we computed the $Af\rho$ parameter as introduced by \citet{Ahearn1984}. In a steady-state, isotropically expanding coma, $Af\rho$ is proportional to the dust production rate and is by construction insensitive to the choice of aperture. It can therefore be used as a proxy for the dust production rate, but only under that assumption. We refer to $Af\rho$ below simply as the $Af\rho$ proxy, to keep the distinction from the physical quantity it traces. We test the steady-state assumption below, through the aperture dependence of $Af\rho$ (Section~\ref{subsec:morphology_afrho}). We derived the $Af\rho$ values from our $J$-band light curve using the standard relation:
\begin{equation}
    Af\rho = \frac{4 r_{\text{H}}^2 \Delta^2}{\rho} 10^{0.4 (m_{\odot} - m_{\text{c}})},
\label{eq:afrho}
\end{equation}
where $\rho = 5000\text{~km}$ represents the physical radius of our photometric aperture at the comet's distance, $m_{\text{c}}$ is the observed apparent magnitude of the comet, and $m_{\odot} = -27.90\text{~mag}$ is the apparent $J$-band magnitude of the Sun \citep{Willmer2018}.

\begin{figure}
\centering
\includegraphics[width=\columnwidth]{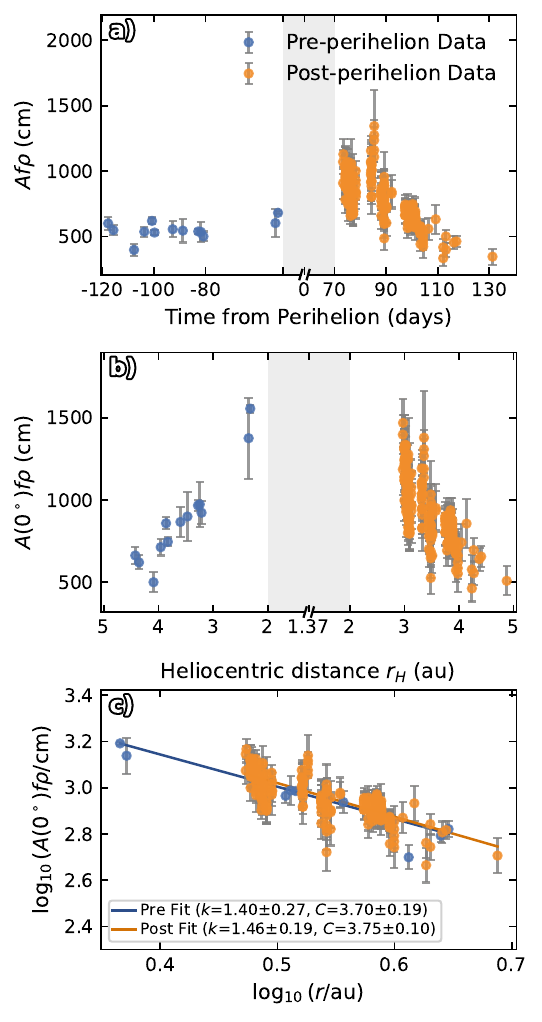}
\caption{$Af\rho$ proxy profiles and power-law fitting results of comet 3I/ATLAS.
Panel a: Temporal evolution of the raw $J$-band $Af\rho$ values as a function of time relative to the perihelion. The horizontal axis is broken at the perihelion ($t = 0$~days). Pre-perihelion data are shown in blue and post-perihelion data in orange.
Panel b: Phase-corrected $A(0^\circ)f\rho$ proxy plotted against heliocentric distance $r_{\text{H}}$. The axis is split at the true perihelion distance ($q \approx 1.37$~au).
Panel c: Logarithmic power-law fitting ($\log_{10}[A(0^\circ)f\rho] = -k \log_{10}(r_{\text{H}}) + C$) of the $Af\rho$ proxy. The solid lines represent the corresponding weighted least-squares fits. The resulting heliocentric indexes $k$ and constants $C$ are indicated in the legend.}
\label{fig:Afrou}
\end{figure}

The temporal evolution of the raw $Af\rho(\alpha)$ is presented in panel a of Fig.~\ref{fig:Afrou}. Before perihelion, the $Af\rho$ values remain relatively stable, clustering mostly around $500$-$600$~cm with no clear secular trend over the observed range. In the post-perihelion phase, the measurements show a larger scatter and an overall decline with increasing heliocentric distance, superimposed with variations associated with the changing phase angle.

To remove the geometric effect caused by phase angle ($\alpha$), we normalized the parameters to a $0^\circ$ phase angle using the linear phase correction formula:
\begin{equation}
    A(0^\circ)f\rho = Af\rho(\alpha) \times 10^{0.4 \beta \alpha},
\end{equation}
where the phase coefficient $\beta$ is adopted as $0.039~\mathrm{mag\cdot deg^{-1}}$ based on our analysis in Section~3.1. The phase-corrected $A(0^\circ)f\rho$ as a function of heliocentric distance is illustrated in panel b of Fig.~\ref{fig:Afrou}. After correcting for the phase effect, the $A(0^\circ)f\rho$ values range from approximately 400 to 1600~cm across both the pre- and post-perihelion phases covering $r_{\text{H}} \approx 2.3$--$4.9\text{~au}$.The $Af\rho$ proxy increases systematically as the comet approaches the Sun and declines as it recedes.

To further characterize the dependence of the $Af\rho$ proxy on the heliocentric distance, we fitted the phase-corrected data with a power-law relation,
\begin{equation}
    \log_{10}[A(0^\circ)f\rho] = -k \log_{10}(r_{\text{H}}) + C,
\label{eq:k}
\end{equation} independently for the pre- and post-perihelion phases (Panel c of Fig.~\ref{fig:Afrou}). Employing a weighted least-squares fit, we obtained $k_{\text{pre}} = 1.40 \pm 0.27$ with $C_{\text{pre}} = 3.70 \pm 0.19$, and $k_{\text{post}} = 1.46 \pm 0.19$ with $C_{\text{post}} = 3.75 \pm 0.10$, broadly consistent with $k_{\text{pre}} = 1.24 \pm 0.02$ in \citet{FraserGillan2026}.

The corresponding log--log slope of $Af\rho$ with $r_{\rm H}$ was tabulated by \citet{Ahearn1995}, whose $k_{\rm AH}$ has a median of $-1.88$ for their sample. The subscript distinguishes their sign convention from the positive index $k$ of Eq.~(\ref{eq:k}); the two are related by $k_{\rm AH} = -k$. The brightness index of Eq.~(\ref{eq:magnitude}) is then
\begin{equation}
n = k + 2\,,
\label{eq:nk}
\end{equation}
the factor of two arising from the $r_{\rm H}^2$ dependence of the projected area of a
fixed linear aperture.

\subsection{Coma dynamics and aperture dependence of $Af\rho$}
\label{subsec:morphology_afrho}

\begin{figure*}[htbp]
\centering
\includegraphics[width=\textwidth]{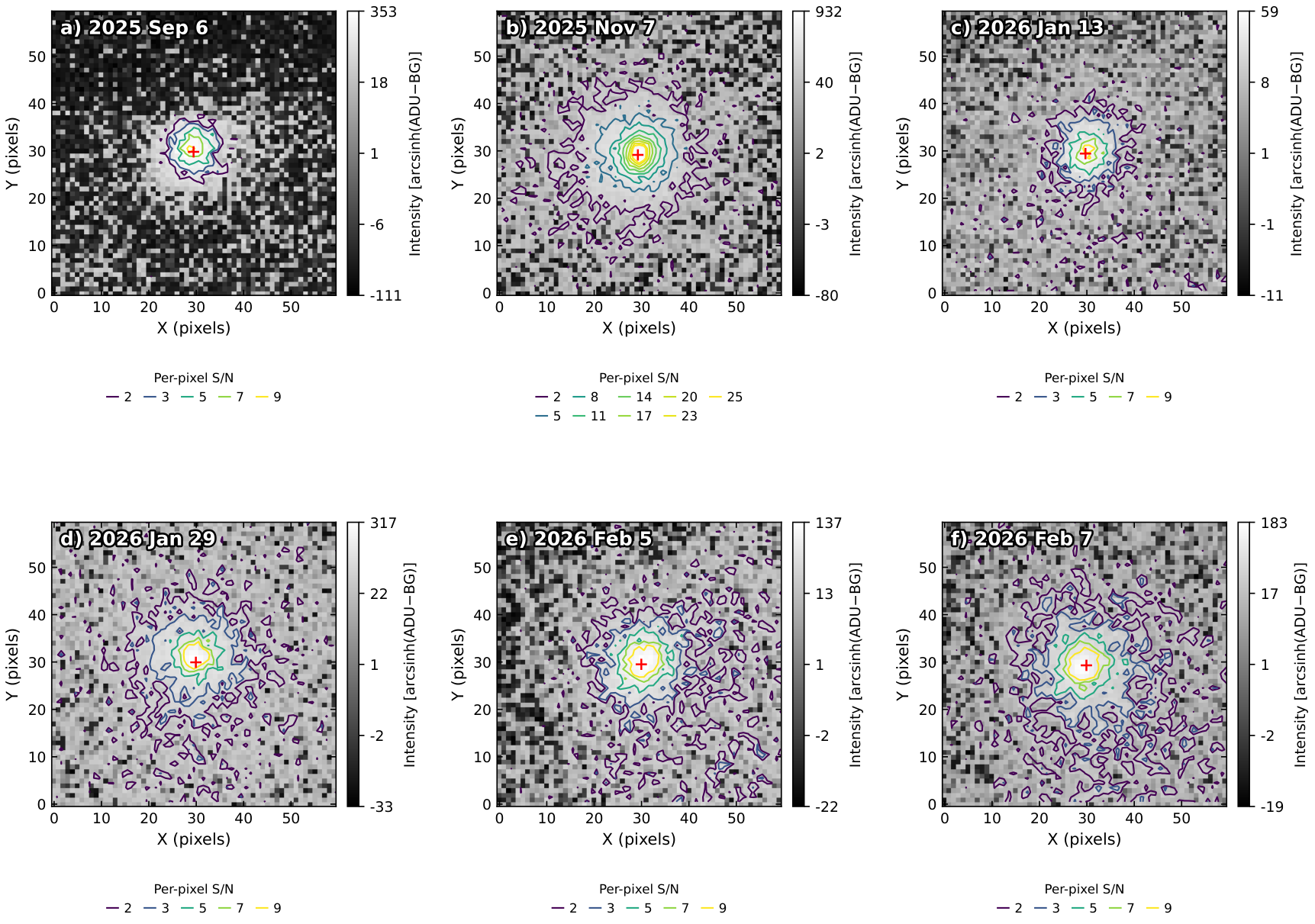}
\caption{Evolution of the near-infrared coma morphology of comet 3I/ATLAS. Panels a--f are arranged chronologically.
Panel a: Pre-perihelion $J$-band stack on 2025 September 6 ($-53$~days relative to perihelion) with an effective exposure time of $t_{\rm exp} = 1380$~s, obtained via the YNAOIR camera.
Panel b: Post-perihelion $K$-band stack on 2025 November 7 ($+10$~days) with $t_{\rm exp} = 145$~s, taken by the MCT camera shortly after perihelion passage.
Panel c: $J$-band stack on 2026 January 13 ($+76$~days) with $t_{\rm exp} = 6840$~s, captured using the commercial-grade sNIRII 640 camera.
Panels d--f: Post-perihelion $J$-band stacks ($t_{\rm exp} = 3240$~s for each) observed on 2026 January 29 ($+92$~days), February 5 ($+99$~days), and February 7 ($+101$~days), respectively, using the YNAOIR camera.
Each panel displays a $60 \times 60$ pixel cutout centered on the optocenter of the comet. The contours are drawn at fixed per-pixel signal-to-noise ratios of $S/N = 2, 3, 5, 7, 9$ above the local background median, providing a uniform contour definition across panels observed with different detectors and integration times (panel b, taken when the comet was brightest, uses additional levels up to $S/N=25$). The color scale shows the ${\rm arcsinh}(ADU-BG)$ intensity. No discernible tail structures are observed across all epochs under current detection thresholds.}
\label{fig:morphology}
\end{figure*}

To illustrate the evolution of the coma morphology throughout the observing campaign, we selected six representative stacked images covering different observational phases (Fig.~\ref{fig:morphology}). The selected epochs span the pre- and post-perihelion phases, providing examples from different heliocentric distances and instrumental configurations. No prominent asymmetric tail structures were identified within the sensitivity limits of our observations.

The coma appears quasi-spherical and persistent, which is an observational limit: the detectability of low-surface-brightness features depends on the image sensitivity, seeing, and the stacking procedure. The signal-to-noise ratio in our data restricts the detection of faint structures in the outer coma, where the surface brightness falls steeply with distance from the nucleus. The viewing geometry associated with the highly inclined retrograde orbit and the low phase angles ($0^\circ$--$24^\circ$) additionally suppresses the apparent extension of any dust structure through foreshortening, so that weak asymmetries would blend into the bright inner coma.

To quantitatively characterize the dust density distribution that governs this symmetric appearance, we consider the cometary surface brightness profile $I(\rho) \propto \rho^{-\gamma}$, where $\gamma$ is the power-law index. Under a classical, isotropic steady-state expansion model, the spatial dust density scales as $\rho^{-2}$, resulting in a projected surface brightness slope of $\gamma = 1.0$ \citep{Jewitt1987}.

In practice, directly fitting the radial surface brightness profiles within annuli introduces severe non-physical instabilities. This is because the inner core of the coma is heavily distorted by the atmospheric PSF, whose influence on the real surface brightness is unavoidable \citep{Hui2018}.

To secure a robust result, we utilized the multi-aperture $Af\rho$ methodology as a more stable indicator of the global coma profile. Built upon the foundational definition of $Af\rho$ by \citet{Ahearn1984}, a series of subsequent studies developed a framework to parameterize the dust coma structure via the logarithmic slope of integrated fluxes \citep{Szabo2010, MazzottaEpifani2011}. In this framework, the spatial profile index $\gamma$ is directly related to the multi-aperture $Af\rho$ measurements via the linear model:
\begin{equation}
\log_{10}(Af\rho) = (1 - \gamma) \log_{10}\rho + C,
\label{eq:afrho_fit}
\end{equation}
where $\rho$ is the projected physical aperture radius and $C$ is a constant offset. We computed the binned $Af\rho$ values for each night across 11 discrete apertures spanning from $\rho = 5000$ to $10000~\mathrm{km}$ with a uniform increment of $500~\mathrm{km}$, and performed a Weighted Least Squares (WLS) linear regression based on Equation~(\ref{eq:afrho_fit}).

\begin{figure}[htbp]
\centering
\includegraphics[width=\columnwidth]{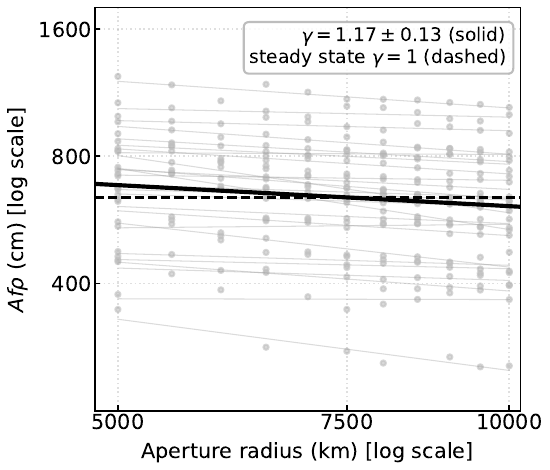}
\caption{Log–log multi-aperture $Af\rho$ profiles for the 26 post-perihelion nights (gray). The near-parallel gray lines indicate a common radial profile index, while their vertical spread reflects night-to-night differences in the overall dust abundance. The thick solid line marks the mean slope $\gamma = 1.17$, with a night-to-night scatter of 0.13, and the dashed line marks the steady-state expectation $\gamma = 1$.The measured index is therefore close to, but slightly steeper than, the classical steady-state coma value.}
\label{fig:afrho_profiles}
\end{figure}

The multi-aperture $Af\rho$ profiles and their corresponding fits across our 26-night observations post-perihelion are displayed in Fig.~\ref{fig:afrho_profiles}. Since extended-aperture measurements are not available for all pre-perihelion epochs due to the contamination rejection described above, we restrict the radial $Af\rho$ analysis to the post-perihelion dataset.

When evaluated via the log-log linear regression of Equation~(\ref{eq:afrho_fit}) (Fig.~\ref{fig:afrho_profiles}), the best-fit slope $(1-\gamma)$ yields a baseline for the power-law index of $\gamma = 1.17 \pm 0.13$, ranging between $0.97$ and $1.48$. This result indicates that the dust coma of Comet 3I generally maintained a quasi-steady expansion state throughout the monitoring campaign during post-perihelion. It therefore supports, although it does not prove, the steady-state assumption that underlies the $Af\rho$ proxy of Section~\ref{subsec:k}; the 17\% excess indicates that the coma is only approximately steady over the sampled range in aperture.

\section{Discussion}

The near-infrared observations of 3I provide a comprehensive view of its J-band brightness and $Af\rho$ proxy over the observed heliocentric distance range.
The multi-aperture $Af\rho$ analysis reveals a coma expansion consistent with a quasi-steady-state dust outflow, with a spatial profile index of $\gamma \approx 1.17$ derived from the post-perihelion data. This supports the validity of the quasi-steady-state $Af\rho$ framework for the post-perihelion branch; in applying it also to the pre-perihelion data we assume that the coma structure was similar before perihelion.
The $J$-band brightness evolution follows a relatively shallow heliocentric dependence, characterized by an brightness index of $n\sim3.4-3.5$ and a corresponding $Af\rho$ index of $k\sim1.4-1.5$.
Both the brightness evolution and the phase-corrected $Af\rho$ show no significant pre- and post-perihelion asymmetry across the $\sim2.3-4.9~\mathrm{au}$ range.
These results allow us to examine how the $J$-band brightness and the $Af\rho$ proxy evolve with heliocentric distance, to compare the dust and the gas activity of 3I, and to assess
which dust properties could shape the observed near-infrared behavior.

In the following subsections, we first discuss the heliocentric-distance dependence of the activity indices and compare our results with previous observations.
We then give possible reasons for the shallow heliocentric indices and compare the $Af\rho$ index $k$ with gas production measurements.
Finally, we try to analyze the dust activity across perihelion, compare 3I with Solar System comets to help constrain the dust dynamics of this interstellar comet.

\subsection{Heliocentric-distance dependence and consistency of the activity indices}
\label{subsec:heliocentric-dependence}

It is necessary to first establish whether $n$ and $k$ can be treated as global constants over the full heliocentric-distance range probed by 3I, or whether they instead vary with $r_H$. As shown below, both a tentative near-perihelion estimate for 3I itself and precedents from other comets indicate the latter:
the heliocentric indices of 3I appear to steepen toward smaller $r_H$. Consequently, the post-perihelion indices of $n\sim3.4$--$3.5$ and $k\sim1.4$--$1.5$ derived in Sections~\ref{lightcurve} and \ref{subsec:k}, obtained over $r_H\sim2.3$--$4.9~\mathrm{au}$, should be understood as effective, regime-specific indices representative of this particular outer range, rather than as global descriptors of the comet's activity law.

Although our $J$-band observations give consistent brightness and $Af\rho$ indices on the two sides of perihelion over $2.3$--$4.9$~au, the behavior immediately around perihelion
remains poorly sampled.
To obtain a tentative constraint on this phase, we incorporate a single $K$-band
measurement obtained on 2025 November 7 ($+10$ days after perihelion) with the SYSU 80\,cm.
The observation gives $m_K=10.95\pm0.06$ mag.
Using the near-infrared color measured by IRSF in 2025 July,
$J-K_s=0.25\pm0.07$ (the weighted mean of the four nights, with the night-to-night scatter quoted as the uncertainty; Section~\ref{subsec:reduction}), we convert this measurement to a  color-equivalent $J$-band magnitude of
$J=11.19\pm0.09$ mag, assuming that the $J-K$ color remained approximately constant during the perihelion passage.

Our IRSF color on 2025 July 25--28 is broadly consistent with the
near-infrared continuum measured with SpeX in July
\citep{Kareta2025}. Earlier that month, \citet{Bolin2026} measured
a redder $J-K_s$ color with MOSFIRE on July 11, obtaining
$0.69 \pm 0.20$ mag in a $2.16''$-radius aperture and
$0.49 \pm 0.20$ mag in a $1.44''$-radius aperture. Given this
aperture dependence and the two-week separation between the
observations, the origin of the July difference remains unclear.
After perihelion, their MOSFIRE imaging on 2026 February 6 gave
$J-K_s = 0.30 \pm 0.05$ mag, consistent with our July IRSF color.
Their GNIRS spectra from 2025 December 1--2 also gave similar
values ($0.21$--$0.22$ mag), although these synthetic colors
sample only part of each passband. Optical monitoring likewise
found no significant color evolution \citep{Graykowski2026}.
For the November 7 conversion, we therefore retain our
simultaneous IRSF measurement as a representative color. The
actual $J-K_s$ on that date remains unconstrained by simultaneous
photometry.

Combining this near-perihelion estimate with our first post-perihelion $J$-band observation on 2026 January 10 yields an implied brightness index of $n=4.30\pm0.16$ over the inner heliocentric distance range of $1.40$--$2.97~\mathrm{au}$.
This value is steeper than the brightness index derived from the outer post-perihelion range ($2.97$--$4.87~\mathrm{au}$), suggesting that the brightness evolution may become stronger closer to perihelion.

The main uncertainty in this estimate arises from the assumption of a constant
$J-K$ color during the perihelion passage.
To evaluate the influence of possible color variations, we repeat the calculation by
allowing the adopted color index to vary by $\pm0.2$ mag ($J-K = 0.05$--$0.45$ mag).
This interval is 1.5--3 times the uncertainty of the constraints discussed above,
namely our own night-to-night scatter (0.07 mag) and the range allowed by the SpeX
spectrum, and it brackets the solar color ($J-K_s \approx 0.36$).
The resulting brightness index changes to a range of
$n=3.90$--$4.70$ over $1.40$--$2.97~\mathrm{au}$, which remains above the brightness index measured at larger heliocentric distances.
Therefore, although the exact value of the near-perihelion brightness index depends on the assumed color, the indication of a steeper index near perihelion is relatively insensitive to reasonable variations in the adopted $J-K$ color. However, because this estimate relies on a single color-converted photometric point, it should be regarded as an indication of possible enhanced brightness near perihelion rather than a direct measurement.

This tentative result is broadly consistent with the steeper heliocentric dependence reported by \citet{Moreno2026}, who derived $n=4.3$--$5.3$ over $1.8$--$4.3~\mathrm{au}$ after perihelion. \citet{Zhang2026} reported a much steeper brightening rate of approximately $n=7.5\pm1.0$ from observations obtained during 2025 September--October, when 3I was approaching perihelion at heliocentric distances $\lesssim2.5~\mathrm{au}$.
This value is substantially steeper than both our outer-range $J$-band index of $n\sim3.4$--$3.5$ and the optical indices of $n\sim3.8$--$3.9$ reported at larger heliocentric distances \citep{Hartman2026,JewittLuu2025}. Although the measurements are not directly comparable because of differences in wavelength, aperture, and observing epoch, the available measurements suggest that the heliocentric dependence of 3I may become steeper toward smaller heliocentric distances. Our tentative near-perihelion value of $n=4.30\pm0.16$ is consistent with such a steepening relative to the outer-range $J$-band activity, but is substantially shallower than the $7.5\pm1.0$ slope reported by \citet{Zhang2026}.

Such heliocentric-dependent steepening of the brightness index is not unique to 3I. For a
sample of long-period comets monitored over a wide range of heliocentric distances,
\citet{Holt2024} demonstrated that a single power-law fit does not adequately describe the
brightening behavior across the full observed distance range, with the local slope varying
between different distance regimes. While the specific regime and the dominant volatile
species driving this behavior differ from those relevant to 3I near perihelion, this result
illustrates that heliocentric indices derived from data covering only a limited
range of $r_H$ should, in general, be interpreted as local rather than global descriptors of
cometary activity.

Taken together, these results indicate that the heliocentric-distance dependence of 3I's
brightness and $Af\rho$ proxy unlikely to be described by a single power law across its full observed
range, and that the post-perihelion indices derived in this work should be understood as
representative of the $r_H\sim2.3$--$4.9~\mathrm{au}$ regime specifically. Any comparison in the following sections should take account of their heliocentric-distance ranges.

With this regime dependence in mind, we compare our derived $J$-band brightness index with
previous measurements obtained using different instruments and in the optical bands. Our
values of $n\sim3.4$--$3.5$ are broadly consistent with previous measurements
obtained using different instruments and in the optical bands, although they are somewhat shallower.
For example, \citet{Hartman2026} reported
$n=3.94\pm0.10$ over $8$--$2~\mathrm{au}$ using multi-instrument optical observations,
while \citet{JewittLuu2025} derived
$n=3.8\pm0.3$ over $4.6$--$1.8~\mathrm{au}$ in the $R$ band.
Our $J$-band values of $n\sim3.4-3.5$ therefore indicate a broadly consistent heliocentric evolution, albeit with a somewhat shallower dependence in the near-infrared.

\subsection{Physical origin of the shallow heliocentric index}
\label{subsec:physical-origin}

Why is the observed heliocentric index shallower than expected for a simple
insolation-driven activity model? In this subsection we first establish the relevant
reference framework and then examine, in turn, the roles of the dust ejection velocity, the
grain-size distribution, and the finite residence time of dust within the photometric
aperture in shaping the shallow index.

For a quasi-steady, spherically symmetric outflow, Eq.~(\ref{eq:afrho}) reduces to
\begin{equation}
Af\rho \;\propto\; \frac{Q_d\,\sigma}{v},
\label{eq:afrho_qsv}
\end{equation}
with $Q_d$ the grain ejection rate, $\sigma$ the mean cross-section per grain and $v$ the ejection speed, independent of the aperture radius \citep{Ahearn1984}. Since this holds
whatever the heliocentric dependence of $Q_d$, $\sigma$ and $v$, it supplies the framework used below to interpret $k$; its validity for our data is supported by $\gamma\simeq1.17$
(Section~\ref{subsec:morphology_afrho}), assuming the coma structure was similar before perihelion.

A commonly used idealized reference scenario is obtained by adding two further layers of
assumption on top of this framework. First, if the volatile production rate is assumed to
scale directly with the absorbed solar energy, the incident solar flux varying as
$r_{\rm H}^{-2}$ implies $Q_{\rm gas}\propto r_{\rm H}^{-2}$. Second, if dust production
follows the gas production rate proportionally, with no additional heliocentric dependence
introduced by dust dynamics --- that is, $Q_d\propto Q_{\rm gas}$ with $\sigma$ and $v$
constant in Eq.~(\ref{eq:afrho_qsv}) --- the dust-scattering cross-section within a fixed
aperture is expected to scale as $Af\rho\propto r_{\rm H}^{-2}$, i.e., $k=2$. Since the
observed $J$-band brightness further includes the inverse-square dilution of sunlight, this
limiting case corresponds to an apparent brightness dependence of $F_J\propto r_{\rm H}^{-4}$,
or $n=4$. These values, $n=4$ and $k=2$, thus serve as reference points for a simple,
insolation-driven and gas-coupled dust-production scenario.

The first layer of this idealized picture is already contradicted by the gas measurements
available for 3I: \citet{Tan2026} derived $m_{\rm H_2O,pre}=5.9\pm0.8$ and
$m_{\rm H_2O,post}=3.3\pm0.3$ for the water production rate, both far from the idealized value of
2. Such departures are unsurprising given the well-known complexity of real cometary nuclei
--- thermal inertia, non-uniform active areas, and mantling can all decouple the volatile
production rate from a simple instantaneous energy balance --- and a detailed treatment of
nucleus thermal physics is beyond the scope of this work.

The second layer whether dust production simply tracks gas production can be
examined qualitatively by comparing $k$ with $m$. If dust production were directly and
proportionally coupled to gas outflow, $k$ would be expected to follow the same
heliocentric trend as $m$. Instead, we find that $m$ is substantially
steeper than $k$ ($k_{\rm pre}=1.40\pm0.27$, $k_{\rm post}=1.46\pm0.19$; Section~\ref{subsec:k}),
and while the water production rate shows a pronounced pre-post asymmetry, our
phase-corrected $Af\rho$ is consistent with a single index across perihelion.
We stress that the heliocentric-distance ranges sampled by the two studies only partially overlap before perihelion and are largely
distinct after perihelion (Section~\ref{subsec:heliocentric-dependence}), so this comparison
cannot be used to constrain the two indices quantitatively. Taken only as a qualitative,
direction-of-effect argument, the shallower and near-constant behavior of the $Af\rho$ proxy
relative to the steeper and asymmetric gas production is consistent with dust production not
being a simple, instantaneous response to volatile sublimation.

A further, more quantitative check can be made using Eq.~(\ref{eq:afrho_qsv}) directly. If
the dust ejection velocity follows the canonical scaling $v\propto r_{\rm H}^{-1/2}$
commonly adopted for cometary gas expansion, and $\sigma$ is assumed constant, then
$Af\rho\propto Q_d\, r_{\rm H}^{1/2}$, so that a measured index $k$ implies an effective dust
production index of $k_{\rm eff}=k+0.5$. Applying this to our post-perihelion values gives
$k_{\rm eff}\approx1.90$--$1.96$, close to the idealized value of 2. This suggests that a
heliocentric-dependent ejection velocity could, by itself, account for much of the
difference between our measured $k$ and the idealized $k=2$. We emphasize that
$v\propto r_{\rm H}^{-1/2}$ is a generic cometary scaling rather than a measurement specific
to 3I; a single gas expansion velocity measurement available for 3I \citep{Biver2026} suggests that such canonical assumptions should be regarded as
approximate. This estimate should therefore be read as an illustrative, order-of-magnitude
check rather than a quantitative determination of $k_{\rm eff}$.

The grain-size distribution provides a second, purely qualitative contributing mechanism.
For a differential size distribution $dn/da\propto a^{-\alpha}$ with $3<\alpha<4$ --- a range
commonly found for cometary dust --- the total dust mass is dominated by the largest grains,
while the scattering cross-section, and hence $Af\rho$, remains dominated by the smallest
grains. Since the size-distribution normalization is fixed by the total dust mass, an
increase in the maximum grain size near perihelion, as larger grains are lifted by stronger
gas drag, would divert part of that mass budget away from small grains, partially offsetting
their contribution to the cross-section and thus suppressing the observed index $k$ below
its value in the absence of such grain-size evolution. As neither $\alpha$ nor the
heliocentric dependence of the maximum grain size is constrained by our data, this mechanism
can only be discussed qualitatively.

Finally, large grains with low terminal velocities can remain within the photometric aperture
for an extended period, so that the measured cross-section retains a memory of dust released
at earlier heliocentric distances \citep{Jewitt2021}. Unlike the velocity and grain-size
effects discussed above, which act on the average heliocentric slope, this residence-time
effect primarily smooths the response of the observed coma brightness to short-term
variations in production rate, and may contribute to the small night-to-night scatter, but cannot by itself produce the observed pre-post agreement (Section~\ref{subsec:symmetry}).

Taken together, the measured $n$ and $k$ should be regarded as effective heliocentric indices
that reflect the combined influence of the true dust production rate, the heliocentric
dependence of the dust ejection velocity, and the evolving grain-size distribution within the
fixed photometric aperture, rather than as direct measurements of the instantaneous volatile
production rate. Because the present observations do not independently constrain the dust
ejection velocity, the grain-size distribution, or their heliocentric dependence, the
relative contribution of each mechanism cannot be uniquely determined from our data alone.

\subsection{Comparison of the pre- and post-perihelion activity}
\label{subsec:symmetry}

The heliocentric brightness evolution of 3I shows no significant pre- and post-perihelion
asymmetry over the sampled distance range. As discussed in Section~\ref{lightcurve}, both the
slope and normalization of the phase- and distance-corrected $J$-band brightness relation are
consistent between the pre- and post-perihelion branches, and the phase-corrected $Af\rho$
values likewise show closely matching indices, $k_{\rm pre}=1.40\pm0.27$ and
$k_{\rm post}=1.46\pm0.19$ (Section~\ref{subsec:k}).

Such agreement is not the norm among Solar System comets: analyses of their light curves have
shown that pre- and post-perihelion asymmetries are common, with both pre-perihelion and
post-perihelion enhancements reported \citep{SosaFernandez2009, Ferrin2010}, generally
attributed to differences in the physical processes controlling activity. For 3I itself, the gas production rate shows a comparably strong asymmetry, with
\citet{Tan2026} deriving $m_{\rm H_2O,pre}=5.9\pm0.8$ and $m_{\rm H_2O,post}=3.3\pm0.3$ (Section~\ref{subsec:physical-origin}).
The near-constant dust index found here therefore stands in contrast to both the general
tendency of Solar System comets and the specific behavior of 3I's own gas production.

The near-constant dust index may itself reflect an intrinsic property of 3I over
the sampled heliocentric-distance range. The consistency is directly constrained only where the two branches
overlap in $r_{\rm H}$ ($\sim$2.97–4.43 au); outside this range the pre- and post-perihelion
data probe complementary distances, so the consistency is best regarded as
characterizing this overlapping interval.
This is consistent with a simpler picture in which the $Af\rho$ proxy evolves with a single heliocentric index around perihelion. Since the gas production index changes markedly across perihelion, such a single dust index would imply that the dust is not simply tracking the instantaneous gas production (Section~\ref{subsec:physical-origin}).

A large-grain residence-time effect provides a complementary mechanism. With an aperture radius of 5000 km and grain terminal
speeds of a few m s$^{-1}$, the residence time is $\tau\sim\rho/v\sim10$–20 d, corresponding
to $\lesssim$0.5 au of heliocentric motion. This timescale is long enough to smooth over
variations shorter than $\sim$20 d, and hence to suppress transient activity or short
periodic modulations that our time sampling would otherwise resolve (Section
\ref{lightcurve}). It is, however, too short to account for the equality of the pre- and
post-perihelion slopes, which are derived over $\sim$120 d windows, and thus cannot by
itself produce the observed agreement. We therefore regard the residence-time effect
mainly as a mechanism that attenuates short-term structure.

\section{Conclusions}
\label{sec:conclusions}

In this work, we presented a long-term near-infrared photometric study of the interstellar comet 3I/ATLAS, based primarily on $J$-band observations obtained with the SYSU 80~cm Infrared Telescope and complemented by multi-band observations with the IRSF/SIRIUS instrument. The observations span from 2025 July to 2026 March and probe the comet over heliocentric distances of $r_{\mathrm{H}}\sim2.3{-}4.9$\,au during both the pre- and post-perihelion phases. The main conclusions are summarized as follows.

\begin{enumerate}[label=\arabic*)]
  \item The $J$-band light curve brightens and fades with a similar slope on the two
  sides of perihelion. The joint Bayesian fit gives $n_{\mathrm{pre}}=3.35\pm0.25$ and
  $n_{\mathrm{post}}=3.46\pm0.20$; the difference, $+0.11\pm0.38$, is consistent with zero,
  so no significant pre--post asymmetry is detected over the sampled range.

  \item The $Af\rho$ proxy follows a single heliocentric index on both sides of perihelion:
  $k_{\mathrm{pre}}=1.40\pm0.27$ and $k_{\mathrm{post}}=1.46\pm0.19$ for a 5000\,km aperture
  radius. These values satisfy $n\simeq k+2$, as the definitions of the two indices require.
  No asymmetric tail or jet is detected above the sensitivity limits of our images.

  \item The multi-aperture profiles give $\gamma=1.17\pm0.13$, close to the $\gamma=1$ of a classical steady-state, isotropically expanding coma, so the coma remained broadly quasi-steady over the post-perihelion campaign.

  \item The indices $n\simeq3.4$--$3.5$ and $k\simeq1.4$--$1.5$ are substantially shallower
  than the $n=4$ and $k=2$ expected for an insolation-driven, gas-coupled dust-production
  scenario, which is already contradicted by the steeper and strongly asymmetric
  water-production indices of 3I ($m_{\mathrm{pre}}=5.9\pm0.8$, $m_{\mathrm{post}}=3.3\pm0.3$).
  A heliocentric ejection velocity $v\propto r_{\mathrm{H}}^{-1/2}$ alone implies
  $k_{\mathrm{eff}}\approx1.90$--$1.96$, close to 2, but rests on a scaling not verified for
  3I; an evolving grain-size distribution would further lower $k$ by diverting mass from the
  small grains that dominate the cross-section. Both remain possible, and the present data
  do not distinguish between them.

  \item Unlike the pre--post asymmetries common among Solar System comets, and unlike the
  pronounced asymmetry in 3I's own water production rate, the $Af\rho$ proxy is consistent
  with a single index across perihelion over $r_{\mathrm{H}}\simeq2.3$--$4.9$\,au. The
  agreement is most plausibly intrinsic, the long residence time of the dust providing only
  a secondary smoothing of short-term variations and accounting for the absence of detected
  short-period modulation.
\end{enumerate}

These near-infrared observations provide complementary constraints on the heliocentric evolution, spatial coma structure, and dust dynamics of 3I/ATLAS, contributing to a more complete understanding of the physical nature of this interstellar visitor. Future work combining higher-cadence monitoring closer to perihelion with independent constraints on the dust ejection velocity and grain-size distribution would help to test these interpretations more quantitatively.

\section*{Data availability}
The individual $J$-band photometric measurements of 3I/ATLAS from the SYSU 80\,cm Infrared Telescope and the IRSF, together with the $Af\rho$ values derived from the SYSU photometry using a projected aperture radius of 5000~km, will be made available in machine-readable form at the CDS via \url{https://cdsarc.cds.unistra.fr/viz-bin/cat/J/A+A}.

\begin{acknowledgements}
The SYSU 80~cm infrared telescope is operated and managed by the Department of
Astronomy, Sun Yat-sen University. It is partially supported by the Guangdong
Provincial Demonstration Center project of Experimental Education in 2023 (The
Center of Experimental Physics and Astronomy Education). J.-Y. Li acknowledges the support by the 2024 Xinjiang Autonomous Region Tianchi Talent Program and by Natural Science Foundation of Xinjiang Uygur Autonomous Region No. 2025D01E62. Y.-J. Liu acknowledges support from the China National Space Administration (KJSP2023020105) and the National Key Research and Development Program of China (Grant No.~2025YFF0511202).
\end{acknowledgements}

\bibliographystyle{aa}
\bibliography{refs}

\begin{appendix}
\nolinenumbers
\onecolumn
\section{Observing log and instrument configurations}

\begin{table}[!htbp]
\caption{Summary of the observations of 3I/ATLAS.}
\label{tab:obslog}
\centering
\scriptsize
\renewcommand{\arraystretch}{1.15}
\setlength{\tabcolsep}{4pt}

\begin{tabular}{cccccccccccc}
\hline\hline
\multirow{2}{*}{Date (UTC)} &
\multirow{2}{*}{\begin{tabular}[c]{@{}c@{}}DFP$^{a}$\\(day)\end{tabular}} &
\multirow{2}{*}{\begin{tabular}[c]{@{}c@{}}$r^{b}$\\(au)\end{tabular}} &
\multirow{2}{*}{\begin{tabular}[c]{@{}c@{}}$\Delta^{c}$\\(au)\end{tabular}} &
\multirow{2}{*}{\begin{tabular}[c]{@{}c@{}}$\alpha^{d}$\\($^\circ$)\end{tabular}} &
\multirow{2}{*}{\begin{tabular}[c]{@{}c@{}}Instrument$^{e}$\end{tabular}} &
\multirow{2}{*}{Band} &
\multirow{2}{*}{\begin{tabular}[c]{@{}c@{}}Exp time\\(s)\end{tabular}} &
\multirow{2}{*}{Nframes} &
\multirow{2}{*}{\begin{tabular}[c]{@{}c@{}}Total exp\\(s)\end{tabular}} &
\multirow{2}{*}{\begin{tabular}[c]{@{}c@{}}Photometric\\points$^{f}$\end{tabular}} &
\multirow{2}{*}{\begin{tabular}[c]{@{}c@{}}Mean usable integration\\per point$^{f}$ (s)\end{tabular}} \\
& & & & & & & & & & & \\
\hline
2025 July 3        & -117.81 & 4.43 & 3.43 & 2.74  & YNAOIR  & J & 20 &   75 & 1500  & 1 & 1500 \\
2025 July 5        & -115.77 & 4.36 & 3.37 & 3.43  & YNAOIR  & J & 20 &   47 & 940   & 1 & 940 \\
2025 July 13       & -107.77 & 4.09 & 3.16 & 6.37  & YNAOIR  & J & 20 &   87 & 1740  & 1 & 1740 \\
2025 July 17       & -103.79 & 3.96 & 3.07 & 7.94  & YNAOIR  & J & 20 &   75 & 1500  & 1 & 1500 \\
2025 July 20       & -100.81 & 3.86 & 3.00 & 9.15  & YNAOIR  & J & 20 &   59 & 1180  & 1 & 1180 \\
2025 July 21       &  -99.83 & 3.83 & 2.98 & 9.55  & YNAOIR  & J & 20 &   74 & 1480  & 1 & 1480 \\
2025 July 25       &  -95.62 & 3.69 & 2.91 & 11.30 & SIRIUS  & J/H/$K_s$ & 30 & 357 & 10710 & 1 & 10710 \\
2025 July 26       &  -94.62 & 3.66 & 2.89 & 11.71 & SIRIUS  & J/H/$K_s$ & 30 & 361 & 10830 & 1 & 10830 \\
2025 July 27       &  -93.58 & 3.63 & 2.87 & 12.13 & SIRIUS  & J/H/$K_s$ & 30 & 406 & 12180 & 1 & 12180 \\
2025 July 28       &  -92.78 & 3.60 & 2.86 & 12.46 & YNAOIR  & J & 20 &   53 & 1060  & 1 & 1060 \\
2025 July 28       &  -92.66 & 3.60 & 2.86 & 12.52 & SIRIUS  & J/H/$K_s$ & 30 & 152 & 4560  & 1 & 4560 \\
2025 August 1      &  -88.85 & 3.47 & 2.80 & 14.06 & YNAOIR  & J & 20 &   59 & 1180  & 1 & 1180 \\
2025 August 7      &  -82.85 & 3.28 & 2.73 & 16.40 & YNAOIR  & J & 20 &  113 & 2260  & 1 & 2260 \\
2025 August 8      &  -81.85 & 3.25 & 2.72 & 16.77 & YNAOIR  & J & 20 &  122 & 2440  & 1 & 2440 \\
2025 August 9      &  -80.85 & 3.21 & 2.71 & 17.14 & YNAOIR  & J & 20 &  161 & 3220  & 1 & 3220 \\
2025 September 6   &  -52.94 & 2.35 & 2.56 & 23.19 & YNAOIR  & J & 20 &   69 & 1380  & 1 & 1380 \\
2025 September 7   &  -51.93 & 2.32 & 2.56 & 23.20 & YNAOIR  & J & 20 &   85 & 1700  & 1 & 1700 \\
2025 November 7$^{g}$ &  9.84 & 1.40 & 2.20 & 19.22 & MCT & K &  5 &   29 & 145   & / & / \\
2026 January 10    &   73.28 & 2.97 & 2.04 & 7.40  & sNIRII 640 & J &  5 &  339 & 1695  & 3 & 565 \\
2026 January 11    &   74.23 & 3.01 & 2.07 & 6.65  & sNIRII 640 & J &  5 & 2052 & 10260 & 18 & 570 \\
2026 January 12    &   75.24 & 3.03 & 2.09 & 6.11  & sNIRII 640 & J &  5 & 1482 & 7410  & 13 & 570 \\
2026 January 13    &   76.30 & 3.07 & 2.11 & 5.34  & sNIRII 640 & J &  5 & 3192 & 15960 & 28 & 570 \\
2026 January 14    &   77.18 & 3.10 & 2.14 & 4.78  & sNIRII 640 & J &  5 & 1140 & 5700  & 10 & 570 \\
2026 January 15    &   78.20 & 3.13 & 2.16 & 4.13  & sNIRII 640 & J &  5 &  684 & 3420  & 6 & 570 \\
2026 January 21    &   84.32 & 3.32 & 2.34 & 0.81  & sNIRII 640 & J &  5 & 1824 & 9120  & 16 & 570 \\
2026 January 22    &   85.36 & 3.36 & 2.37 & 0.71  & sNIRII 640 & J &  5 &  570 & 2850  & 5 & 570 \\
2026 January 25    &   88.12 & 3.45 & 2.47 & 1.70  & sNIRII 640 & J &  5 & 1140 & 5700  & 10 & 570 \\
2026 January 26    &   89.23 & 3.48 & 2.51 & 2.21  & sNIRII 640 & J &  5 & 1596 & 7980  & 14 & 570 \\
2026 January 27    &   90.10 & 3.51 & 2.54 & 2.58  & sNIRII 640 & J &  5 &  570 & 2850  & 5 & 570 \\
2026 January 29    &   92.12 & 3.58 & 2.61 & 3.44  & YNAOIR  & J & 20 &   54 & 1080  & 2 & 540 \\
\pagebreak
2026 February 3    &   97.37 & 3.75 & 2.81 & 5.41  & YNAOIR  & J & 20 &  189 & 3780  & 7 & 540 \\
2026 February 4    &   98.30 & 3.78 & 2.85 & 5.72  & YNAOIR  & J & 20 &  216 & 4320  & 8 & 540 \\
2026 February 5    &   99.30 & 3.81 & 2.89 & 6.03  & YNAOIR  & J & 20 &  513 & 10260 & 19 & 540 \\
2026 February 6    &  100.23 & 3.84 & 2.93 & 6.33  & YNAOIR  & J & 20 &  567 & 11340 & 21 & 540 \\
2026 February 7    &  101.25 & 3.88 & 2.97 & 6.62  & YNAOIR  & J & 20 &  621 & 12420 & 23 & 540 \\
2026 February 9    &  103.27 & 3.94 & 3.06 & 7.18  & YNAOIR  & J & 20 &  351 & 7020  & 13 & 540 \\
2026 February 10   &  104.34 & 3.98 & 3.10 & 7.45  & YNAOIR  & J & 20 &  135 & 2700  & 5 & 540 \\
2026 February 12   &  106.37 & 4.04 & 3.19 & 7.92  & YNAOIR  & J & 20 &   26 & 520   & 1 & 520 \\
2026 February 15   &  109.20 & 4.14 & 3.32 & 8.52  & YNAOIR  & J & 20 &   76 & 1520  & 1 & 1520 \\
2026 February 18   &  112.11 & 4.24 & 3.45 & 9.05  & YNAOIR  & J & 20 &   54 & 1080  & 2 & 540 \\
2026 February 19   &  113.18 & 4.27 & 3.50 & 9.22  & YNAOIR  & J & 20 &   54 & 1080  & 2 & 540 \\
2026 February 22   &  116.24 & 4.37 & 3.65 & 9.65  & YNAOIR  & J & 20 &   73 & 1460  & 1 & 1460 \\
2026 February 23   &  117.24 & 4.40 & 3.69 & 9.77  & YNAOIR  & J & 20 &   84 & 1680  & 1 & 1680 \\
2026 March 9       &  131.23 & 4.87 & 4.38 & 10.73 & YNAOIR  & J & 20 &  166 & 3320  & 1 & 3320 \\
\hline\hline
\end{tabular}

\vspace{2mm}
\begin{minipage}{\textwidth}
\footnotesize
$^{a}$ Days from perihelion, computed using the median observing time of each night. Negative values are before perihelion, positive values after.\\
$^{b}$ Heliocentric distance.\\
$^{c}$ Geocentric distance.\\
$^{d}$ Phase angle.\\
$^{e}$ Instrument configurations are summarized in Table~\ref{tab:instrument}. YNAOIR and sNIRII 640 were used for the primary $J$-band monitoring; IRSF/SIRIUS provided additional $J/H/K_s$ measurements.\\
$^{f}$  Photometric points entering the light curve and the mean usable integration per point. Pre-perihelion, all usable frames of each night were combined into a single point. Post-perihelion, one point was derived per telescope pointing, with a typical usable integration of $\approx$570 s (sNIRII 640, $114\times5$ s) or $\approx$540 s (YNAOIR, $27\times20$ s); a few low-$S/N$ nights consist of a single point with a longer usable integration ($\approx$25--55 min). The usable integration is smaller than the nominal pointing interval because of readout overhead and the rejection of frames taken during pointing settling or with tracking jitter.\\
$^{g}$ The 2025 November 7 $K$-band observation is not used in the $J$-band light curve; it is used only for the color-converted near-perihelion estimate in Sect.~\ref{subsec:heliocentric-dependence}.
\end{minipage}
\end{table}

\begin{table}[!htbp]
\centering
\caption{Summary of the instrument configurations used for the near-infrared observations of 3I/ATLAS.}
\label{tab:instrument}
\scriptsize
\renewcommand{\arraystretch}{1.15}
\setlength{\tabcolsep}{6pt}

\begin{tabular}{cccccc}
\hline\hline
Instrument & Facility & Detector type & Detector format & FoV & Band\\
\hline
YNAOIR &
SYSU 80\,cm Infrared Telescope &
InGaAs &
$1280\times1024$ pixels &
$10'\times 8'$ &
$J$
\\
sNIRII 640 &
SYSU 80\,cm Infrared Telescope &
InGaAs &
$640\times512$ pixels &
$5'\times 4'$ &
$J$
\\
MCT$^{\mathrm{a}}$ &
SYSU 80\,cm Infrared Telescope &
HgCdTe &
3 chips ($640\times512$ pixels each) &
$3\times(5'\times 4')$ &
$K$
\\
SIRIUS &
Infrared Survey Facility &
HgCdTe&
$1024\times 1024$ pixels &
$7.8'\times 7.8'$ &
$J/H/K_s$
\\
\hline\hline
\end{tabular}

\par
\raggedright
\vspace{3pt}
\noindent
\footnotesize
$^{\mathrm{a}}$The MCT Mosaic detector consists of three HgCdTe chips, each with a format of $640\times512$ pixels. The observation of 3I was centered on the middle chip.

\end{table}
\end{appendix}
\end{document}